\documentclass[aps,pra,reprint]{revtex4-2}
\usepackage{graphicx}
\usepackage{dcolumn}
\usepackage{bm}
\usepackage{amsthm} 
\usepackage{amsmath}
\usepackage{amssymb}
\usepackage{bbm}
\usepackage{enumitem}
\usepackage[normalem]{ulem} 
\DeclareMathOperator{\tr}{Tr}
\DeclareMathOperator{\ran}{rank}
\DeclareMathOperator{\rn}{range}

\newcommand{\CC}{\mathbbm{C}}

\newcommand{\HHH}{\mathcal{H}}

\newcommand{\id}{\mathbbm{1}}
\newcommand{\idm}{\mathbf{I}}

\newcommand{\bra}[1]{\langle #1 |}
\newcommand{\ket}[1]{| #1 \rangle}
\newcommand{\braket}[2]{\langle #1 | #2\rangle} 
\newcommand{\ketbra}[2]{| #1 \rangle\langle #2|}

\newtheorem{rmk}{Remark}
\newtheorem*{note*}{Note}
\newtheorem*{rmk*}{Remark}

\theoremstyle{definition}  

\newtheorem{thm}{Theorem}

\newtheorem{prop}{Proposition}
\newtheorem{cor}{Corollary}

\usepackage[unicode=true,pdfusetitle,
 bookmarks=true,bookmarksnumbered=false,bookmarksopen=false,
 breaklinks=false,pdfborder={0 0 0},backref=false,colorlinks=true,citecolor=blue,linkcolor=blue,urlcolor=blue]
 {hyperref}

\begin{document}

\title{Masking of quantum channels in arbitrary dimension}
\author{Mallika Mondal}
\email{mallikamondal0926@gmail.com}
\author{Indu Bala}

\author{Debanjan Dey Sarkar}

\author{Swapan Rana}

\author{Preeti Parashar}
\email{parashar@isical.ac.in}
\affiliation{Physics and Applied Mathematics Unit, Indian Statistical Institute, Kolkata, India}
\date{\today}

\begin{abstract}

Recently, Honeycutt \textit{et al.} [Phys. Rev. A \textbf{113}, 042457 (2026)] have extended the concept of quantum state masking to the channel level. They obtained the necessary and sufficient condition for masking a qubit channel with the identity channel: the channel must be unital and have a pure-state fixed point, and asked if it characterizes maskability beyond qubits. In this work, we explore these conditions for higher-dimensional channels and find that the unital property remains necessary, as in the qubit case. However, we provide an explicit counterexample showing that the unital property of a channel and the presence of a pure-state fixed point are no longer sufficient in higher dimensions. The commutation property of the channel's Kraus operators is shown to be a sufficient condition, which nonetheless also becomes necessary in the qubit case. Finally, we establish a general necessary and sufficient condition for masking an arbitrary-dimensional channel with the identity channel. It turns out that only Schur channels are maskable with the identity channel.
\end{abstract}
\maketitle


\section{\label{sec:Introduction}Introduction}

The fundamental principles of quantum mechanics impose a critical boundary for quantum state manipulation. This results in elegant no-go theorems, for example, the no-cloning theorem \cite{wootters1982single} forbids copying an unknown quantum state. The no-broadcasting theorem further extends the above limitation to the mixed state level \cite{NoBroadcastMixed,No-BroadcastingClassical}. The perfect erasure of quantum information is not possible due to the no-deleting theorem \cite{kumar2000impossibility}. The quantum information that seems to vanish from the subsystems of a composite system actually resides in the global correlations \cite{InformationHiddenCorrelations} and forms the basis for the concept of state masking introduced by Modi \textit{et al.} \cite{statemask}. Quantum state masking further implies the impossibility of quantum bit commitment \cite{Uncondition_No_Bit_com} in general. The above no-go theorems play a crucial role in different security protocols \cite{Secret2,entanglementforsecretsharing,QKD}. Quantum state masking is actually a controlled delocalization scenario of the no-hiding theorem. There is no universal masker for all arbitrary states. However, a nice geometric freedom exists that leads to masking of a certain class of states. The states, belonging to the same great hyperdisk, can be masked. Moreover, masking of quantum states has been explored in the multipartite setting \cite{multipartitemasking}. Also it is not possible to successfully hide or mask an informationally complete set of quantum states \cite{NoHidingMaskingForIcstate}. Quantum state masking is also explored approximately and probabilistically \cite{Prob_Approx_Mask,Det_vs_Prob}, and it has been established that there cannot exist a universal probabilistic masker. The role of entanglement is also investigated with regard to the masking of mixed states in Ref.~\cite{SAHA2025130750}. The concept of state masking is also explored in the quantum thermodynamics domain, providing different no-go results \cite{Thermo_Nogo}.
\par Information processing tasks are highly dependent on the transmission of states through quantum channels \cite{Watrous_2018, Wilde_2017, Nielsen_Chuang_2010,leditsky_quantum}. A trade-off between classical information that can be transmitted through a quantum channel and the information leakage about a secret reference state to the receiver is studied in \cite{Classicalstatechannelmasking}. Thus, it was desirable to extend the knowledge of static state masking to the dynamical level. Towards this, Honeycutt \textit{et al.} have recently provided the crucial notion of quantum channel masking \cite{Chitambar}. Consider a set of channels from which one channel is applied and just like state masking, one cannot infer the identity of that channel from local subchannels obtained by using an isometry. The authors demonstrated that the information of the channel's identity lies again in the bipartite correlations and the masking conditions of unitaries are directly linked with the formation of a pairwise commuting set. Also a restricted class of Pauli channels was shown to be maskable. In the recent article \cite{bai2026quantum} Bai \textit{et al.} have mainly focused on masking of a family of quantum channels having arbitrary input and qubit output, whereas our work discusses general dimensions for both input and output.
\par Let us now consider the specific problem of quantum channel masking. What conditions must be met to mask a quantum channel with the identity channel $(\Phi,id)$? In this context, the unital property and the pure state fixed point of the channel are necessary and sufficient conditions in the qubit scenario \cite{Chitambar}. A natural question then arises: what will be the conditions on a higher-dimensional channel to be maskable with the identity channel? Do the conditions in the qubit setting still hold?    
\begin{figure}[h]
\includegraphics[width=\linewidth, height=0.5\textheight, keepaspectratio]{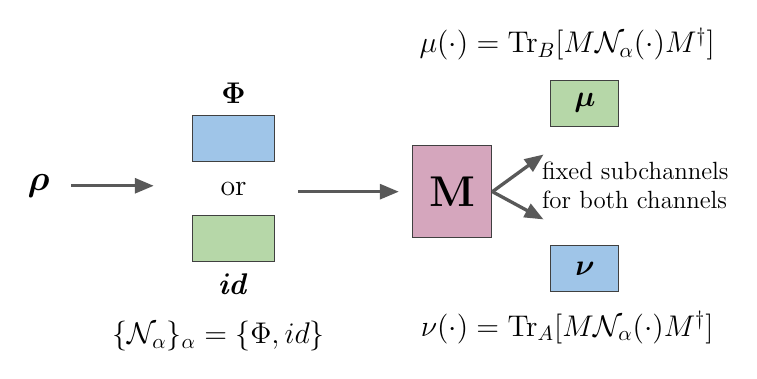}
    \caption{(Color online) A schematic diagram of channel masking where a higher-dimensional channel ($\Phi$) is masked with the identity ($id$) channel.}
    \label{fig:Gen_Mask}
\end{figure} 
In this article, we have addressed this problem, and shown via a counterexample that the masking conditions of a qubit channel remain necessary, but are no longer sufficient in higher dimensions. So, we obtain a sufficient condition for masking a higher-dimensional channel. Finally, we derive a general necessary and sufficient condition for an arbitrary higher-dimensional channel to be maskable with the identity channel. It turns out that only the Schur product channels are maskable with the identity channel. 

\section{\label{sec: Preliminaries}Preliminaries}
\subsection{Masking of Quantum States}
We now recapitulate some key formulations introduced in the earlier literature to establish a platform for our work. Firstly, we explore the mathematical conditions for masking quantum states \cite{statemask}.
\par Consider a set of states $\mathcal{J}=\{\ket{\chi_{k} }\}_{k}$ that resides in the Hilbert space $\mathcal{H}_S$. Suppose there exists an isometry $M: \mathcal{H}_S \to \mathcal{H}_{PQ}$ which obeys $M^\dagger M=\id_{S}$, where $M$ is termed as the masker for the set $\mathcal{J}$ if the global states $\ket{\xi_{k}}_{PQ}:= M \ket{\chi_{k}}$ generate exactly identical reduced states regardless of $k$, i.e., 
\begin{equation}
    \label{statemaskeqn}
\rho_P=\tr_{Q}\ket{\xi_{k}}\bra{\xi_{k}},\quad \rho_Q=\tr_{P}\ket{\xi_{k}}\bra{\xi_{k}},\quad\forall k.
\end{equation} 
So, every $\ket{\xi_k}$ will give the same marginal for $P$. Similarly, the marginals of $Q$ from every $\ket{\xi_k}$ will be equal. The identity of the state is encoded in the parameter $k$. The local density matrices have no idea about the input state's parameter and this secret information lies in the bipartite correlation between $P$ and $Q$. Importantly, $M$ strictly needs to be an isometric masker instead of a completely positive and trace-preserving map (CPTP) to avoid unwanted information leakage.

\subsection{Extension of Masking to the Channel level}
We now shift our focus to the physical evolution processes of quantum states by discussing the masking of quantum channels introduced in \cite{Chitambar}. Consider a family of channels $\mathcal{G}=\{\mathcal{N}_{\alpha}\}$ where each $\mathcal{N}_{\alpha}$ maps $\mathcal{B}(\mathcal{H}_{S^{\prime}})$ to $\mathcal{B}(\mathcal{H}_{S})$, where $\mathcal{B}(\mathcal{H}_S)$ represents the set of all bounded linear operators on $\HHH_S$ (whereas $\mathcal{D}(\HHH_S)$ will denote the set of all states on $\HHH_S$). The family $\mathcal{G}$ is maskable if there exists an isometry $M:\mathcal{H}_{S}\to \mathcal{H}_{AB}$ (for arbitrary finite-dimensional Hilbert spaces $\mathcal{H}_A, \mathcal{H}_B$) that satisfies
\begin{equation}
    \label{channelmaskeqn}
\mu(\cdot)=\tr_{B}[M\mathcal{N}_{\alpha}(\cdot)M^\dagger],\, \nu(\cdot)=\tr_{A}[M\mathcal{N}_{\alpha}(\cdot)M^\dagger],
\end{equation} 
where $\mu(\cdot)$ and $\nu(\cdot)$ are local subchannels that do not reveal information about the label $\alpha$, i.e., which channel has been applied. We will mainly focus on the masking of a higher-dimensional quantum channel ($S' = S$) with the identity channel in the following Sections. In the qubit setting, the masking conditions were obtained using the Bloch sphere representation. But there is no Bloch sphere representation in higher dimensions. Therefore, we obtain conditions by using basic masking definitions and our analysis is independent of the dimension of the channel. Throughout this article, we follow the framework of \cite{Chitambar} for channel masking: (i) the masker is an isometry and (ii) $\{\Phi,id\}$ is the maskable set, i.e., the channel $\Phi$ is masked with the identity channel $id$.  

\section{\label{Sec:Main_Results} Main results}
The unital property and pure state fixed point are the necessary and sufficient conditions for masking a qubit channel with the identity channel. These motivate us to check whether they are necessary and sufficient for higher-dimensional channels also. In the following, we use an example of a qutrit channel satisfying the qubit setting conditions but which is not maskable with the identity channel. 
\begin{thm}\label{Counterthm}
  If a unital channel has a pure-state fixed point then it need not be maskable.
\end{thm}  
\begin{proof}
We will prove the above by providing a counterexample. 
    Define a channel (mixed unitary) 
   \begin{equation}\label{K.r.2}
   \Phi(X)=\frac{1}{2}\sum_{i=1}^2 U_i XU_i^\dagger
   \end{equation} 
\[U_1=\begin{pmatrix}
    1 & 0 & 0\\
    0 & 0 & 1\\
    0 & 1 &0 
\end{pmatrix},\quad U_2=\begin{pmatrix}
    1 & 0 & 0\\
    0 &1 & 0\\
    0 & 0 &-1 
\end{pmatrix} .\]
It can be checked that \[ \Phi(\mathbf{I})=\mathbf{I} \quad \text{and}\quad \Phi(\ket{1}\bra{1})=\ket{1}\bra{1} .\]
Hence, the channel $\Phi$, defined in Eq.~\eqref{K.r.2}, is unital and has a pure state fixed point.
Now we have the following action of $\Phi$ on the basis states: 
\begin{equation}
\begin{aligned}
    \Phi(\ket{1}\bra{2} ) &= \frac{1}{2}\left(\ket{1}\bra{2}+\ket{1}\bra{3}\right),\\
    \Phi(\ket{1}\bra{3}) &=\frac{1}{2}\left(\ket{1}\bra{2}-\ket{1}\bra{3}\right),\\
  \Phi(\ket{2}\bra{3})&=\frac{1}{2}\left(-\ket{2}\bra{3}+\ket{3}\bra{2}\right),\\
   \Phi(\ket{2}\bra{2} ) = \Phi(\ket{3}\bra{3} )&= \frac{1}{2}\left(\ket{2}\bra{2}+\ket{3}\bra{3}\right).
   \end{aligned}
\end{equation}
After imposing the masking condition, 
\begin{align*}
\tr_X\left(M\ket{2}\bra{2}M^\dagger\right)
&=\tr_X\left(M \Phi\left(\ket{2}\bra{2}\right)M^\dagger\right)\\
&=\tr_X\left(M \Phi(\ket{3}\bra{3})M^\dagger\right)\\
&=\tr_X\left(M \ket{3}\bra{3}M^\dagger\right).
\end{align*}
Moreover, we have,
\begin{align*}
\tr_X\left(M \ket{1} \bra{2}M^\dagger\right) &= \tr_X\left(M\Phi\left( \ket{1} \bra{2}\right)M^\dagger\right)\\ 
&= 0 = \tr_X\left(M \ket{1} \bra{3}M^\dagger\right)\\
&= \tr_X\left(M \ket{2} \bra{3}M^\dagger\right)\\
&= \tr_X\left(M\Phi\left( \ket{1} \bra{3}\right)M^\dagger\right)\\
&= \tr_X\left(M\Phi\left( \ket{2} \bra{3}\right)M^\dagger\right).
\end{align*} 
Now, the question is whether such a masker $M$ exists or not.
\par Let us define $M\ket{l}:=\ket{E_l}_{AB}$ so that the above conditions involving the states of the form $\ketbra{l}{p}$ become
 \begin{align}
   \tr_{X}[M\ket{l}\bra{p}M^{\dagger}] &= 0 \, ,\\
 \therefore \tr_{X}[\ket{E_l}\bra{E_p}] &= 0 ,
 \end{align}
 where $l\neq p$ and $(l,p) \in \{(1,2),(1,3),(2,3)\}$.
 We now express these global states using the basis of the Hilbert space $\mathcal{H}_{A}.$
\begin{align}
    \ket{E_l}_{AB} &= \sum_{x} \ket{x}_{A}\ket{\psi_x}_{B},\\
    \ket{E_p}_{AB} &= \sum_{y} \ket{y}_{A}\ket{\tilde{\psi}_{y}}_{B}.
\end{align}
Taking trace over $B$,
\begin{align*}
  \tr_{B}(\ket{E_l}\bra{E_p})=\sum_{x,y} \ket{x}\bra{y}\otimes \braket{\tilde{\psi}_y}{\psi_x}. 
\end{align*}
As $\{\ket{x}\bra{y}\}$ forms a basis, the condition $\tr_{B}[\ket{E_l}\bra{E_p}]=0$ forces $\braket{\tilde{\psi}_y}{\psi_x}=0\, \forall x,y$. So the supports for system $B$ corresponding to $\ket{E_l}$ and $\ket{E_p}$ are orthogonal. Therefore, $\rho_B^l\perp \rho_B^p$. The proof can be done similarly for system $A$ by using this method. In general, we have
\begin{equation}
    \label{proofconditn}
    \rho_X^l\perp \rho_X^p.
\end{equation}
But the masking condition implies that
\begin{equation}
    \label{conditnofmask}
    \rho_X^l = \rho_X^p \,\,.
\end{equation}
However, it is impossible for Eqs.~(\ref{proofconditn}) and (\ref{conditnofmask}) to hold simultaneously. Hence, such type of masker does not exist.
\end{proof}
In this way, we understand that qubit conditions are no longer sufficient in higher dimensions. Now one may ask, are these conditions even necessary? Next, by using the positivity of the conditional mutual information we shall obtain the necessary conditions for a higher-dimensional channel.

\begin{thm}\label{Masking-Unital}
   If a channel $\Phi$ is maskable with the identity channel, then it must be unital.
\end{thm}
\begin{proof}
 Let the channel $\Phi:\mathcal{B}(\mathcal{H}_S)\to \mathcal{B}(\mathcal{H}_S)$ ($\dim\,\mathcal{H}_S:=d\geq 2$) be masked with $id$ by an isometry masker $M:\mathcal{H}_S\to \mathcal{H}_A \otimes \mathcal{H}_B$. First, we define a quantum channel $\mathcal{N}$ and its complementary channel $\mathcal{N}^c$ by \[
     \mathcal{N}(\rho):=\tr_B(M \rho M^\dagger) \text{ and } \mathcal{N}^c(\rho):= \tr_A(M \rho M^\dagger).\]
 
 Due to the channel masking conditions we have respectively, 
\begin{align}
    \tr_B(M \rho M^\dagger)&=\tr_B(M \Phi(\rho) M^\dagger)\label{Eq:MC1}\\
    \implies\quad \mathcal{N}(\rho)&=\mathcal{N}\circ\Phi(\rho)\label{masking_Condition1}.
\end{align}
Again,
\begin{align}
    \tr_A(M \rho M^\dagger)&=\tr_A(M \Phi(\rho) M^\dagger) \label{Eq:MC2}\\
\implies \mathcal{N}^c(\rho)&=\mathcal{N}^c \circ \Phi(\rho).
\label{masking_Condition2}
\end{align}
Let $V:\mathcal{H}_S\to \mathcal{H}_S \otimes \mathcal{H}_E$ be a Stinespring isometry of the channel $\Phi$: 
\begin{equation}
\Phi(\rho)=\tr_E(V\rho V^\dagger).
\end{equation}
Consider a reference system $R$ and the maximally entangled state $|\eta\rangle$, defined as
\begin{equation}
|\eta\rangle=\frac{1}{\sqrt{d}}\sum_{i=1}^d |i\rangle_S \otimes |i\rangle_R.
\end{equation}
Define a pure state of the form,
\begin{equation}
|\zeta\rangle_{ABER}=(M\otimes\mathbbm{1}_E\otimes\id_R)(V\otimes \id_R)|\eta\rangle .
\end{equation}
Since $|\zeta\rangle$ is pure, for the bipartition $ABE|R$ we have 
\begin{equation}
    S(ABE)=S(R)=\log d,
\end{equation}
where $S(\cdot)$ is the von Neumann entropy. Also,
\begin{align*}
    \rho_{ABE}&=(M \otimes \id_E)V  \frac{\mathbf{I}}{d}V^\dagger (M^\dagger \otimes \id_E),\\
    \implies\, \rho_{AB}&=\tr_E\left[(M \otimes \id_E)V  \frac{\mathbf{I}}{d}V^\dagger (M^\dagger \otimes \id_E)\right]\\
    &=M\Phi\left(\frac{\mathbf{I}}{d}\right)M^\dagger.
\end{align*}
Thus,
\begin{equation}
    S(AB)=S\left(M \Phi\left(\frac{\mathbf{I}}{d}\right)M^\dagger\right)=S\left(\Phi\left(\frac{\mathbf{I}}{d}\right)\right),
\end{equation}
since $S(.)$ remains invariant under isometry.

Again, since $|\zeta\rangle$ is pure, for the bipartition $AE|BR$,
\begin{equation}
\label{Eq:S_AE=S_BR}
S(AE)=S(BR).
\end{equation} 
To evaluate this quantity easily, let us define another pure state 
\begin{equation}
\ket{\chi}_{ABR}:=(M \otimes \id_R)\ket{\eta}.
\end{equation}
Then,
\begin{align*}
\tr_A(\ketbra{\chi}{\chi})=\tr_A [(M\otimes \id_R )\ketbra{\eta}{\eta} (M^\dagger \otimes \id_R)]
=\rho_{BR}.
\end{align*}

Therefore, $\ket{\chi}$ and $\ket{\zeta}$ have the same marginal $\rho_{BR}$. Considering \eqref{Eq:S_AE=S_BR} and that $|\chi\rangle$ is pure, for the partition $A|BR$ in the pure state $\ket{\chi}$ we have 
\begin{equation}\label{S_A}
S(A)=S(BR)=S(AE).
\end{equation}
Now, in the final step, we use the nonnegativity of the conditional mutual information for the mixed state $\rho^\zeta_{ABE}$ \cite{Lieb,hayden2004structure}:
\begin{align}
&I(E:B|A)\geq 0,\nonumber\\
&\implies S(AE)+S(AB)-S(A)-S(ABE) \geq 0,\nonumber\\
& \implies S(A)+S\left(\Phi\left(\frac{\mathbf{I}}{d}\right)\right)-S(A)-\log d \geq 0,\nonumber\\
&\implies S\left(\Phi\left(\frac{\mathbf{I}}{d}\right)\right)\geq \log d.\label{greater}
\end{align}

As $\Phi\left(\frac{\mathbf{I}}{d}\right)$ is a density matrix acting on $\CC^d$,  
\begin{equation}
    S\left(\Phi\left(\frac{\mathbf{I}}{d}\right)\right)\leq \log d.
    \label{lesser}
\end{equation}
From Eqs.~(\ref{greater}) and (\ref{lesser}) it follows that $S\left(\Phi(\frac{\mathbf{I}}{d})\right)= \log d,$ which is possible if and only if $\Phi(\frac{\mathbf{I}}{d})=\frac{\mathbf{I}}{d}$. Therefore, $\Phi$ is a unital channel.
\end{proof}

We recall that, in addition to the unital property, the pure-state fixed point is also an essential condition for masking in the qubit case. In terms of the number of fixed points, a channel is called \emph{ergodic} if it has only a unique fixed point (up to a scalar multiple). In what follows, we will use the characterization of ergodic channels from \cite{Burgarth}.
\begin{prop}\label{ergodic}
    If a channel $\Phi$ is maskable, then it cannot be ergodic.
\end{prop}
\begin{proof}
  Let us assume that the channel $\Phi$ is maskable. Then it is unital by Theorem~\ref{Masking-Unital}. From Eqs.~(\ref{masking_Condition1}) and (\ref{masking_Condition2}) we have
  \begin{equation}\label{Eq:Fix.Phi*}
    \begin{aligned}
  \Phi^*\circ \mathcal{N}^*(\rho)&=\mathcal{N}^*(\rho),\quad \forall \rho\in\mathcal{B}(\mathcal{H}_A),\\
  \Phi^*\circ \mathcal{N}^{c*}(\rho)&= \mathcal{N}^{c*}(\rho),  \quad \forall \rho \in \mathcal{B}(\mathcal{H}_B),
  \end{aligned}
\end{equation}
where $\Phi^*$, $\mathcal{N}^*$, and $\mathcal{N}^{c*}$ are dual maps of $\Phi$, $\mathcal{N}$, and $\mathcal{N}^{c}$ respectively.
From Eq.~\eqref{Eq:Fix.Phi*} it follows that both $\mathcal{N}^*(\rho)$ and $\mathcal{N}^{c*}(\rho)$ are fixed points of $\Phi^*$ for all $\rho$, and hence for all arbitrary operators $X$ (as positive operators span the whole space) in their respective domains.

    If possible, let $\Phi$ be ergodic, so that up to a scalar multiplication, $\mathbf{I}_S$ is the only fixed point of $\Phi$ (by unitality). As $\Phi$ is unital, $\Phi^*$ has the exact same fixed points as $\Phi$. This forces $\mathcal{N}^*(X)$ and $\mathcal{N}^{c*}(X)$ to be proportional to the identity $\mathbf{I}_S$, for all $X$ in their respective domains: 
    \begin{equation}\label{Eq:N*.and.Nc*.are.Constant}
    \mathcal{N}^*(X_A) = c_A(X_A) \mathbf{I}_S, \quad \mathcal{N}^{c*}(X_B) = c_B(X_B) \mathbf{I}_S,
    \end{equation}
    for all $X_A \in \mathcal{B}(\mathcal{H}_A)$ and $X_B \in \mathcal{B}(\mathcal{H}_B)$. For every input state $\rho \in \mathcal{D}(\mathcal{H}_S)$ and  $X_A \in \mathcal{B}(\mathcal{H}_A)$, trace duality gives
    \[
    \tr\!\left[X_A^\dagger \mathcal{N}(\rho)\right] = \tr\!\left[\mathcal{N}^*(X_A)^\dagger \rho\right] = \overline{c_A(X_A)}\tr(\rho) = \overline{c_A(X_A)},
    \]
    which is independent of $\rho$. Since this holds for all operators $X_A \in \mathcal{B}(\mathcal{H}_A)$, $\mathcal{N}(\rho)$ is independent of $\rho$ (e.g., by setting $X_A=\ketbra{j}{i}_A$), i.e., a constant channel. Hence, 
    \begin{equation}\label{Eq:N.is.constant}
    \mathcal{N}(\rho)=\mathcal{N}\left(\mathbf{I}_S/d\right):=\sigma_A.
    \end{equation} 
Similarly, $\mathcal{N}^c$ is also a constant channel: 
\begin{equation}\label{Eq:Nc.is.constant}
	\mathcal{N}^c(\rho)=\mathcal{N}^c\left(\mathbf{I}_S/d\right):=\sigma_B.
\end{equation} 
However, Eqs.~\eqref{Eq:N.is.constant}--\eqref{Eq:Nc.is.constant} together with Eqs.~\eqref{Eq:MC1}--\eqref{Eq:MC2} show that the masker $M$ is masking all quantum states $\rho\in\mathcal{D}(\mathcal{H}_S)$, violating the No-Masking Theorem~\cite{statemask}.
\end{proof}

\begin{rmk}
 \label{ergodicConverse}
   The converse of Proposition~\ref{ergodic} is not true in general. 
\end{rmk}
\begin{proof}
	The channel given in Eq.~\eqref{K.r.2} is neither ergodic (as it has more than one linearly independent fixed point, e.g., $\mathbf{I}$ and $\ketbra{1}{1}$), nor maskable (as proved in Theorem~\ref{Counterthm}).
\end{proof}
	We note, however, that a non-ergodic channel can also be maskable, as in the following example.
    
    Consider the completely dephasing channel $\Delta$, given by
    \[
     \Delta(\rho)=\sum_{l} \bra{l}\rho\ket{l}\ketbra{l}{l}. 
     \]
    Consider a masker $M$ such that $M \ket{l}=\ket{ll}$. Let $\rho=\sum_{l,m} \rho_{l,m} \ket{l}\bra{m}$.
\begin{equation*}\therefore \, \tr_X (M\rho M^\dagger) = \sum_l \rho_{ll} \ketbra{l}{l}=\tr_X (M \Delta(\rho) M^\dagger). 
\end{equation*}
Thus, the channel $\Delta$ is maskable with the identity channel. Note that $\Delta(\ketbra{l}{l})=\ketbra{l}{l}\quad \forall l.$ So, $\Delta$ is not an ergodic channel but still maskable. Thus, we conclude that non-ergodic channels can be maskable or non-maskable. 

Therefore, non-ergodicity of the channel is a necessary, but not a sufficient condition for maskability. We now prove another necessary condition. 
\begin{prop}\label{prop:first}
      If a unital channel is maskable, then it has a projector fixed point $0< P<\mathbf{I}$.
\end{prop}
       \begin{proof}
    Since the channel is maskable, it is unital as proved in Theorem~\ref{Masking-Unital}. Theorem 12 of \cite{Burgarth} states that if the unital channel is ergodic, then there does not exist any projector which will be a fixed point of that channel. Since in our case the channel is unital but not ergodic, there will exist a projector $P$ ($0 < P < \mathbf{I}$) such that 
    $\Phi(P)=P.$ 
   \end{proof}
We shall now apply Theorem~\ref{Masking-Unital} and Proposition~\ref{ergodic}, to recover the necessary condition for qubit masking established by Honeycutt \textit{et al.} \cite{Chitambar}. 
\begin{prop}\label{prop2}
    A qubit channel $\Phi$ is maskable if and only if its Kraus operators commute.
\end{prop}
    \begin{proof}
    If we assume the qubit channel to be maskable, then it will be unital, and every unital qubit channel can be expressed as a mixed unitary channel as \cite{Choi:2023iys},
    \[\Phi(X)=\sum_i p_i U_iXU_i^\dagger .\]
    From Proposition~\ref{ergodic}, it follows that $\Phi$ cannot be ergodic. Now a unital qubit channel is ergodic if and only if within the set $\{U_i\}$ there exist at least two elements which do not commute \cite{Burgarth}. Since our channel is not ergodic, all $U_i$ operators will commute with each other. If the $U_i$ operators commute, then the channel will be maskable, as will be shown in Theorem~\ref{Krauscom}.
    \end{proof}
  \begin{cor}
        If a qubit channel is maskable then it has a pure state fixed point.
    \end{cor}
   \begin{proof}
       Since the Kraus operators $\{A_i\}$ of the unital qubit maskable channel commute, they will be normal, and hence simultaneously diagonalizable \cite{commutingkrau}. Let us assume $\ket{\gamma}$ to be a common eigenstate. Then 
    \[A_i\ket{\gamma}=\lambda_i \ket{\gamma}\quad \forall\,i\]
    \[A_i\ket{\gamma}\bra{\gamma}A_i^\dagger=|\lambda_i|^2\ket{\gamma}\bra{\gamma} \quad \forall\,i\]
  \[ \sum_i  A_i\ket{\gamma}\bra{\gamma}A_i^\dagger=\ket{\gamma}\bra{\gamma} \sum_i|\lambda_i|^2 .\]
 The completeness condition $\sum_i A^{\dagger}_{i}A_{i}=\id$ implies $\sum_i|\lambda_i|^2=1$.
     \[\therefore \,\sum_i  A_i\ket{\gamma}\bra{\gamma}A_i^\dagger=\ket{\gamma}\bra{\gamma}.\]
 Thus, the maskable qubit channel $\Phi$ has a pure state fixed point.
   \end{proof} 
 This result was shown by Honeycutt \textit{et al.} \cite{Chitambar} using the Bloch sphere representation of a qubit. As our aim is to generalize this to higher dimensions, we use a dimension-independent approach. Next, we obtain a sufficient condition in higher dimensions.
\begin{thm}\label{Krauscom}
    If the Kraus operators of a quantum channel commute, then the channel is maskable with the identity channel.
\end{thm}
\begin{proof}
    Let the Kraus operators $\{A_{a}\}$ of the channel $\Phi$ commute with each other, i.e., $[A_{a},A_{b}]=0$. As discussed in \cite{commutingkrau}, this commutation of Kraus operators together with the completeness relation make them normal, which leads to their simultaneous diagonalizability. So, there exists a common basis $\{\ket{l}\}$ such that 
    \begin{equation}
A_a=\sum_{l} A_{al} \ket{l}\bra{l}.
    \end{equation}
    The completeness condition $\sum_{a}A_{a}^{\dagger} A_{a}=\id$ forces $\sum_{a}|A_{al}|^2=1$ for every $l$. Thus, $\Phi(\ket{l}\bra{l})= \ket{l}\bra{l}.$ Consequently, $\bra{l}\Phi(\rho)\ket{l}=\bra{l}\rho\ket{l} \quad \forall \,  l.$
     Define a masker $M$ such that $M\ket{l}=\ket{ll}$, and consider $\rho=\sum_{l,m}\rho_{l,m}\ket{l}\bra{m}$. Then,
\begin{equation}
        \tr_{X}[M \rho M^{\dagger}]=\sum_{l}\rho_{ll}\ket{l}\bra{l}=\tr_{X}[M \Phi(\rho) M^{\dagger}],
\end{equation} where $X=A\,\text{or}\,B.$ Therefore, the maskability condition is satisfied.
\end{proof}
\subsection{\label{Sec:NS} Necessary and Sufficient condition in arbitrary dimensions}
So far we have obtained the necessary and sufficient conditions separately. Hence, a general if and only if condition is desirable for quantum channel masking in arbitrary dimensions. We provide this condition via the following Theorem.
\begin{thm}
    For a $d$-dimensional quantum channel $\Phi$, the following statements are equivalent:
    \begin{enumerate}[label=(\roman*)]
    \item \label{item1} The set $\{\Phi,id\}$ is maskable by an isometry.
     \item \label{item2} The quantum channel $\Phi$ preserves a full eigenbasis of the corresponding Hilbert space.
    \item \label{item3} The channel $\Phi$ is unital and has $(d-1)$ orthogonal pure-state fixed points.
      \item \label{item4} Kraus operators corresponding to the channel $\Phi$ commute with each other.
        \item \label{item5} $\Phi$ is a Schur channel with respect to some orthonormal basis, i.e., $\Phi(\rho) = C \odot \rho$, where $\Phi$ acts as a Hadamard (Schur) product with a positive semidefinite correlation matrix $C \ge 0$ satisfying $C_{ii} = 1$.
    \end{enumerate}
    \end{thm}
\begin{proof} Since \ref{item2} $\equiv$ \ref{item3}, and \ref{item4} $\equiv$ \ref{item5}, it suffices to prove only \ref{item1} $\implies$ \ref{item2}, \ref{item3} $\implies$ \ref{item4}, and \ref{item5} $\implies$ \ref{item1}.

\noindent\ref{item1} $\implies$ \ref{item2}: We will use induction on the dimension $d$. The base case $d=1$ is trivially satisfied. Let us assume the statement is true for all dimensions $<d$ (and arbitrary finite-dimensional target spaces $\HHH_A, \HHH_B$). Since the channel is maskable, by Proposition~\ref{prop:first}, $\Phi$ has a projector fixed point $P$ ($0<P<\mathbf{I}$). Now we can decompose $\HHH_S = \HHH_1 \oplus \HHH_2$, where $\HHH_1 := \rn(P)$ has dimension $d_1 = \ran(P) \in \{1, \dots, d - 1\}$ and $\HHH_2 := \rn(P^\perp)$ has dimension $d_2 = d - d_1 \in \{1, \dots, d - 1\}$. Let $V_j : \HHH_j \rightarrow \HHH_S\,( j = 1, 2)$ be the canonical isometric embeddings ($V_1 V_1^\dagger = P$, $V_2 V_2^\dagger = P^\perp$).

Since $[A_k, P] = 0$ for every $k$ \cite[Theorem~4.25 on p.~229,][]{Watrous_2018}, each Kraus operator splits as $A_k = A_{k,1} \oplus A_{k,2}$ with $A_{k,j} := V_j^\dagger A_k V_j \in \mathcal{B}(\HHH_j)$. Therefore, the restricted map $\Phi_j(\rho_j) := \sum\limits_k A_{k,j} \rho_j A_{k,j}^\dagger$ is a channel on $\HHH_j$ satisfying $\Phi(V_j \rho_j V_j^\dagger) = V_j \Phi_j(\rho_j) V_j^\dagger$ for all $\rho_j \in \mathcal{B}(\HHH_j)$.
  The restricted operator $M_j := M V_j: \HHH_j \to \HHH_A \otimes \HHH_B$ is an isometry ($M_j^\dagger M_j = V_j^\dagger M^\dagger M V_j = I_{\HHH_j}$) whose reduced channels $\mathcal{N}_j(\cdot) := \tr_B[M_j(\cdot)M_j^\dagger] = \mathcal{N}(V_j (\cdot) V_j^\dagger)$ and $\mathcal{N}_j^c(\cdot) := \tr_A[M_j(\cdot)M_j^\dagger] = \mathcal{N}^c(V_j (\cdot) V_j^\dagger)$ satisfy
    \[
    \mathcal{N}_j(\Phi_j(\rho_j)) = \mathcal{N}(\Phi(V_j \rho_j V_j^\dagger)) = \mathcal{N}(V_j \rho_j V_j^\dagger) = \mathcal{N}_j(\rho_j),
    \]
    and analogously $\mathcal{N}^c_j(\Phi_j(\rho_j)) = \mathcal{N}^c_j(\rho_j)$, for all $\rho_j \in \mathcal{D}(\HHH_j)$.

Thus $\{\Phi_1,\idm_{\HHH_1}\}$ and $\{\Phi_2, \idm_{\HHH_2}\}$ are both isometrically maskable on strictly smaller dimensions $d_1, d_2 \leq d - 1$. By the induction hypothesis, $\HHH_1$ admits an orthonormal basis $\{\ket{e_1}, \dots, \ket{e_{d_1}}\}$ of pure fixed points of $\Phi_1$, and $\HHH_2$ admits an orthonormal basis $\{\ket{e_{d_1+1}}, \dots, \ket{e_d}\}$ of pure fixed points of $\Phi_2$. Since $\HHH_1 \perp \HHH_2$ and $\Phi(V_j \ketbra{e_i}{e_i} V_j^\dagger) = V_j \Phi_j(\ketbra{e_i}{e_i}) V_j^\dagger$, the set $\{V_1\ket{e_1}, \dots, V_1\ket{e_{d_1}}, V_2\ket{e_{d_1+1}}, \dots, V_2\ket{e_d}\}$ forms an orthonormal basis of $d$ pure fixed points of $\Phi$ in $\HHH_S$.

\noindent\ref{item3} $\implies$ \ref{item4}:
Let the above orthonormal basis of $d$ pure-state fixed points of $\Phi$ be denoted as $\{|n_i\rangle\}_{i=1}^{d}$. Since $\Phi(\ketbra{n_i}{n_i}) = \ketbra{n_i}{n_i}$, we have $\sum_k |\bra{n_m}A_k\ket{n_i}|^2 = \bra{n_m}\Phi(\ketbra{n_i}{n_i})\ket{n_m} = \delta_{mi}$, which forces $\bra{n_m}A_k\ket{n_i} = 0$ for all $m \neq i$. Thus the Kraus operators of $\Phi$ are diagonal in the $\{|n_i\rangle\}_{i=1}^{d}$ basis, and hence commute with each other.

\noindent\ref{item5} $\implies$ \ref{item1}: This commutation condition of Kraus operators is a sufficient condition for maskability of an arbitrary-dimensional channel with the identity channel as proved in Theorem~\ref{Krauscom}. 
\end{proof}

\section{\label{sec:Conclusion} Conclusion}
We prove that the unitality of a quantum channel remains a necessary condition for its masking with the identity channel in higher dimensions, as in the qubit case. We find that a maskable channel has a projector fixed point, which is a pure-state fixed point in the qubit setting. This immediately reestablishes the necessary and sufficient condition for the qubit case derived in \cite{Chitambar}. However, we show by a counterexample that these conditions are insufficient in higher dimensions. 
Lastly, we provide a necessary and sufficient criterion for the masking of a quantum channel in arbitrary dimension. Unlike state masking, where continuous families of states on great hyperdisks can be masked, masking a channel against the identity eliminates all coherence preservation outside a single classical pointer basis, forcing the channel to act purely as a dephasing (Schur) map in that basis. Our derivations are independent of any Bloch-ball-type representation.

Although this work fully characterizes channel masking in the framework proposed in \cite{Chitambar}, there are many future research directions. First, if the masking set $\{\Phi_\alpha\}$ does not include $id$ (or not all are unitary), then the role of unitality is not clear. However, it seems the result should depend only on the fixed point set of the family and, as such, the results on ergodicity from Ref.~\cite{Burgarth} remain the indispensable tool. Secondly, we can consider the general setting where the masker is any CP map, not limited to isometries. Also, exploring channel masking in the multipartite case is certainly an interesting direction. 

\bibliography{mask}

@article{statemask,
  title = {Masking Quantum Information is Impossible},
  author = {Modi, Kavan and Pati, Arun Kumar and Sen(De), Aditi and Sen, Ujjwal},
  journal = {Phys. Rev. Lett.},
  volume = {120},
  issue = {23},
  pages = {230501},
  numpages = {6},
  year = {2018},
  publisher = {American Physical Society},
  doi = {10.1103/PhysRevLett.120.230501},
  url = {https://link.aps.org/doi/10.1103/PhysRevLett.120.230501}
}

@article{Chitambar,
  title = {Quantum channel masking},
  author = {Honeycutt, Anna and Murray, Hailey and Chitambar, Eric},
  journal = {Phys. Rev. A},
  volume = {113},
  issue = {4},
  pages = {042457},
  numpages = {8},
  year = {2026},
  month = {4},
  publisher = {American Physical Society},
  doi = {10.1103/5r9z-k5qn},
  url = {https://link.aps.org/doi/10.1103/5r9z-k5qn}
}

@article{InformationHiddenCorrelations,
  title = {Quantum Information Cannot Be Completely Hidden in Correlations: Implications for the Black-Hole Information Paradox},
  author = {Braunstein, Samuel L. and Pati, Arun K.},
  journal = {Phys. Rev. Lett.},
  volume = {98},
  issue = {8},
  pages = {080502},
  numpages = {4},
  year = {2007},
  month = {Feb},
  publisher = {American Physical Society},
  doi = {10.1103/PhysRevLett.98.080502},
  url = {https://link.aps.org/doi/10.1103/PhysRevLett.98.080502}
}

@article{wootters1982single,
  title={A single quantum cannot be cloned},
  author={Wootters, William K and Zurek, Wojciech H},
  journal={Nature},
  volume={299},
  number={5886},
  pages={802--803},
  year={1982},
  publisher={Nature Publishing Group UK London},
  url={https://doi.org/10.1038/299802a0}
}

@article{NoBroadcastMixed,
  title = {Noncommuting Mixed States Cannot Be Broadcast},
  author = {Barnum, Howard and Caves, Carlton M. and Fuchs, Christopher A. and Jozsa, Richard and Schumacher, Benjamin},
  journal = {Phys. Rev. Lett.},
  volume = {76},
  issue = {15},
  pages = {2818--2821},
  numpages = {0},
  year = {1996},
  month = {Apr},
  publisher = {American Physical Society},
  doi = {10.1103/PhysRevLett.76.2818},
  url = {https://link.aps.org/doi/10.1103/PhysRevLett.76.2818}
}

@article{No-BroadcastingClassical,
  title = {No-Broadcasting Theorem and Its Classical Counterpart},
  author = {Kalev, Amir and Hen, Itay},
  journal = {Phys. Rev. Lett.},
  volume = {100},
  issue = {21},
  pages = {210502},
  numpages = {4},
  year = {2008},
  month = {May},
  publisher = {American Physical Society},
  doi = {10.1103/PhysRevLett.100.210502},
  url = {https://link.aps.org/doi/10.1103/PhysRevLett.100.210502}
}

@article{kumar2000impossibility,
  title={Impossibility of deleting an unknown quantum state},
  author={Kumar Pati, Arun and Braunstein, Samuel L},
  journal={Nature},
  volume={404},
  number={6774},
  pages={164--165},
  year={2000},
  publisher={Nature Publishing Group},
  url={https://doi.org/10.1038/404130b0}
  }

@article{ multipartitemasking,
  title = {Masking quantum information in multipartite scenario},
  author = {Li, Mao-Sheng and Wang, Yan-Ling},
  journal = {Phys. Rev. A},
  volume = {98},
  issue = {6},
  pages = {062306},
  numpages = {6},
  year = {2018},
  month = {Dec},
  publisher = {American Physical Society},
  doi = {10.1103/PhysRevA.98.062306},
  url = {https://link.aps.org/doi/10.1103/PhysRevA.98.062306}
}

@article{Classicalstatechannelmasking,
  title = {Classical state masking over a quantum channel},
  author = {Pereg, Uzi and Deppe, Christian and Boche, Holger},
  journal = {Phys. Rev. A},
  volume = {105},
  issue = {2},
  pages = {022442},
  numpages = {12},
  year = {2022},
  month = {Feb},
  publisher = {American Physical Society},
  doi = {10.1103/PhysRevA.105.022442},
  url = {https://link.aps.org/doi/10.1103/PhysRevA.105.022442}
}

@article{NoHidingMaskingForIcstate,
  title = {Hiding and masking quantum information in complex and real quantum mechanics},
  author = {Zhu, Huangjun},
  journal = {Phys. Rev. Res.},
  volume = {3},
  issue = {3},
  pages = {033176},
  numpages = {17},
  year = {2021},
  month = {Aug},
  publisher = {American Physical Society},
  doi = {10.1103/PhysRevResearch.3.033176},
  url = {https://link.aps.org/doi/10.1103/PhysRevResearch.3.033176}
}

@article{Burgarth,
   title={Ergodic and mixing quantum channels in finite dimensions},
   volume={15},
   ISSN={1367-2630},
   url={http://dx.doi.org/10.1088/1367-2630/15/7/073045},
   DOI={10.1088/1367-2630/15/7/073045},
   number={7},
   journal={New Journal of Physics},
   publisher={IOP Publishing},
   author={Burgarth, D and Chiribella, G and Giovannetti, V and Perinotti, P and Yuasa, K},
   year={2013},
   month={7}, pages={073045} }

@article{entanglementforsecretsharing,
  title = {Quantum entanglement for secret sharing and secret splitting},
  author = {Karlsson, Anders and Koashi, Masato and Imoto, Nobuyuki},
  journal = {Phys. Rev. A},
  volume = {59},
  issue = {1},
  pages = {162--168},
  numpages = {0},
  year = {1999},
  month = {Jan},
  publisher = {American Physical Society},
  doi = {10.1103/PhysRevA.59.162},
  url = {https://link.aps.org/doi/10.1103/PhysRevA.59.162}
}

@article{commutingkrau,
      title={Commuting {Kraus} operators are normal}, 
      author={Martin Fraas},
      year={2023},
       journal={arXiv:2308.05450},
      month = {Aug},
      url={https://arxiv.org/abs/2308.05450}, 
}

@article{Secret2,
  title = {Quantum secret sharing},
  author = {Hillery, Mark and Bu\ifmmode \check{z}\else \v{z}\fi{}ek, Vladim\'{\i}r and Berthiaume, Andr\'e},
  journal = {Phys. Rev. A},
  volume = {59},
  issue = {3},
  pages = {1829--1834},
  numpages = {0},
  year = {1999},
  month = {Mar},
  publisher = {American Physical Society},
  doi = {10.1103/PhysRevA.59.1829},
  url = {https://link.aps.org/doi/10.1103/PhysRevA.59.1829}
}

@article{Choi:2023iys,
    author = "Choi, Man-Duen and Li, Chi-Kwong",
    title = "{On unital qubit channels}",
    
    doi = "10.26421/qic23.7-8-2",
    journal = "Quant. Inf. Comput.",
    volume = "23",
    number = "7&8",
    pages = "562--576",
    year = "2023"
}

@book{Watrous_2018,
place={Cambridge},
title={The Theory of Quantum Information},
publisher={Cambridge University Press},
url={https://doi.org/10.1017/9781316848142},
author={Watrous, John},
year={2018}
}

@book{Wilde_2017,
place={Cambridge},
edition={2}, 
title={Quantum Information Theory},
publisher={Cambridge University Press},
author={Wilde, Mark M.}, 
year={2017},
url={
https://doi.org/10.1017/9781316809976}
}

@book{Nielsen_Chuang_2010, place={Cambridge}, title={Quantum Computation and Quantum Information: 10th Anniversary Edition}, publisher={Cambridge University Press}, author={Nielsen, Michael A. and Chuang, Isaac L.}, year={2010},url={https://doi.org/10.1017/CBO9780511976667}
}

@article{QKD,
  title = {Quantum cryptography},
  author = {Gisin, Nicolas and Ribordy, Gr{\'e}goire and Tittel, Wolfgang and Zbinden, Hugo},
  journal = {Rev. Mod. Phys.},
  volume = {74},
  issue = {1},
  pages = {145--195},
  numpages = {0},
  year = {2002},
  month = {Mar},
  publisher = {American Physical Society},
  doi = {10.1103/RevModPhys.74.145},
  url = {https://link.aps.org/doi/10.1103/RevModPhys.74.145}
}

@article{Lieb,
    author = {Lieb, Elliott H. and Ruskai, Mary Beth},
    title = {Proof of the strong subadditivity of quantum‐mechanical entropy},
    journal = {Journal of Mathematical Physics},
    volume = {14},
    number = {12},
    pages = {1938-1941},
    year = {1973},
    month = {12},
    issn = {0022-2488},
    doi = {10.1063/1.1666274},
    url = {https://doi.org/10.1063/1.1666274}
}

@article{hayden2004structure,
  title={Structure of states which satisfy strong subadditivity of quantum entropy with equality},
  author={Hayden, Patrick and Jozsa, Richard and Petz, Denes and Winter, Andreas},
  journal={Communications in Mathematical Physics},
  volume={246},
  number={2},
  pages={359--374},
  year={2004},
  publisher={Springer},
  doi={https://doi.org/10.1007/s00220-004-1049-z}
}

@misc{leditsky_quantum,
  author       = {Felix Leditzky},
  title        = {{Quantum Channels: Theory and Applications} },
  note         = {{Lecture Notes for MATH 595: Quantum Information}.},url={https://felixleditzky.info/teaching/ST23/math595qc.html},
  year={2023.}
}

@article{Prob_Approx_Mask,
  title = {Probabilistic and approximate masking of quantum information},
  author = {Li, Mao-Sheng and Modi, Kavan},
  journal = {Phys. Rev. A},
  volume = {102},
  issue = {2},
  pages = {022418},
  numpages = {6},
  year = {2020},
  month = {Aug},
  publisher = {American Physical Society},
  doi = {10.1103/PhysRevA.102.022418},
  url = {https://link.aps.org/doi/10.1103/PhysRevA.102.022418}
}

@article{Det_vs_Prob,
  title = {Deterministic versus probabilistic quantum information masking},
  author = {Li, Bo and Jiang, Shu-han and Liang, Xiao-Bin and Li-Jost, Xianqing and Fan, Heng and Fei, Shao-Ming},
  journal = {Phys. Rev. A},
  volume = {99},
  issue = {5},
  pages = {052343},
  numpages = {4},
  year = {2019},
  month = {May},
  publisher = {American Physical Society},
  doi = {10.1103/PhysRevA.99.052343},
  url = {https://link.aps.org/doi/10.1103/PhysRevA.99.052343}
}

@article{Uncondition_No_Bit_com,
  title = {Unconditionally Secure Quantum Bit Commitment is Impossible},
  author = {Mayers, Dominic},
  journal = {Phys. Rev. Lett.},
  volume = {78},
  issue = {17},
  pages = {3414--3417},
  numpages = {0},
  year = {1997},
  month = {Apr},
  publisher = {American Physical Society},
  doi = {10.1103/PhysRevLett.78.3414},
  url = {https://link.aps.org/doi/10.1103/PhysRevLett.78.3414}
}

@article{bai2026quantum,
  title={Quantum masking channels with qubit outputs: Exact optima and sharp approximation guarantees},
  author={Bai, Chen-Ming and Luo, Yu},
  journal={arXiv:2612.03461},
  year={2026},
  url={https://arxiv.org/abs/2612.03461}
}

@article{SAHA2025130750,
title = {Entanglement-generating unitary operation is indispensable for masking an arbitrary set of quantum states},
journal = {Physics Letters A},
volume = {554},
pages = {130750},
year = {2025},
issn = {0375-9601},
doi = {https://doi.org/10.1016/j.physleta.2025.130750},
url = {https://www.sciencedirect.com/science/article/pii/S0375960125005304},
author = {Debarupa Saha and Priya Ghosh and Ujjwal Sen}
}

@article{Thermo_Nogo,
  title = {No-go results in quantum thermodynamics},
  author = {Guha, Tamal and Alimuddin, Mir and Parashar, Preeti},
  journal = {Phys. Rev. A},
  volume = {101},
  issue = {1},
  pages = {012115},
  numpages = {7},
  year = {2020},
  month = {Jan},
  publisher = {American Physical Society},
  doi = {10.1103/PhysRevA.101.012115},
  url = {https://link.aps.org/doi/10.1103/PhysRevA.101.012115}
}
\end{document}